\documentclass[journal]{IEEEtran}
\usepackage[T1]{fontenc}
\usepackage{amsmath,amssymb}

\usepackage{amsthm}
\usepackage{graphicx}
\usepackage{booktabs}
\usepackage{multirow}
\usepackage{xcolor}
\usepackage{algorithm}
\usepackage{algpseudocode}
\usepackage{url}
\usepackage[hidelinks]{hyperref}

\theoremstyle{plain}
\newtheorem{definition}{Definition}
\newtheorem{proposition}{Proposition}

\newcommand{\LA}{\textsc{LeakAudit}}
\newcommand{\stg}[1]{\textsc{#1}}
\newcommand{\Dbar}{\bar{D}^{(1)}}
\newcommand{\Dlt}{\bar{\Delta}}
\newcommand{\nfz}{NF-$z$}
\algrenewcommand\algorithmicrequire{\textbf{Require:}}
\algrenewcommand\algorithmicreturn{\textbf{return}}
\algnewcommand\algorithmicorelse{\textbf{else if}}

\begin{document}

\title{LeakAudit: Auditing ML-for-EDA Benchmarks\\ for Stage Leakage, Duplicate Leakage,\\ and Tool-Noise Floors}
\author{Jeffery Wu\\ \texttt{j.wu.nj2022@gmail.com}}

\maketitle

\begin{abstract}
A gain reported for a learned physical-design predictor can come from the evaluation instead of the model, yet machine learning for electronic design automation has, to our knowledge, no instrument that checks for this. Because the EDA data generator is a staged, re-runnable flow, three such artifacts can be checked mechanically: \emph{stage leakage}, where a feature postdates the claimed prediction stage; \emph{duplicate leakage}, where identical inputs fall on both sides of a split; and \emph{noise-floor violations}, where the claimed margin is smaller than the tool's response to negligible input perturbations. \LA{} checks them with a flow-stage ontology, duplicate clustering that yields an exposure-free split, and a noise-floor-adjusted significance test. A 3,818-sample CircuitNet-N14 subset contains only 1,484 distinct inputs, so a random five-fold split puts an exact duplicate of the test input in training for 87.5\% of samples. A nearest-neighbor memorizer reaches a congestion structural similarity of 0.921, against 0.378 when duplicates are kept together. OpenROAD-flow-scripts runs of five designs are bit-identical for identical inputs, so the floor needs input perturbation. Of 69 single-run quality-of-results changes of 1--3\% from real knob changes, 39 cannot be distinguished, at the 5\% level, from a $\pm0.5\%$ clock-period jitter (30 on sky130hd); 33 remain so against the conservative detrended floor (24 on sky130hd). A placement-density jitter gives same-order floors on both sky130hd designs; 23 of the 38 sky130hd changes fall below both floors. One global-route metric raises the leave-one-design-out $R^2$ of a ``pre-route'' wirelength predictor from 0.595 to 0.947. On an emulated flow, none of nine layout-level-significant AUC gains among seven hotspot predictors survives the combined noise-floor and design-level test. A twelve-item checklist condenses the findings.
\end{abstract}


\section{Introduction}
Consider a congestion predictor that answers every query with the label map of the most similar training layout. It models nothing and learns nothing. Yet under a random five-fold split of a 3,818-sample subset of CircuitNet-N14 \cite{chai2022circuitnet,chai2023circuitnet,jiang2024circuitnet2}, this 1-nearest-neighbor (1-NN) memorizer reaches a structural similarity (SSIM) of 0.921 to the true congestion map and a design-level Spearman correlation of 0.958, above the 0.952 of a trained gradient-boosted model. Once samples with identical inputs are kept in one fold, it scores 0.378 and 0.595. The predictor has not changed: the samples contain only 1,484 distinct inputs, so the random split had put an exact copy of the test input into training for 87.5\% of them.

The example raises a question that readers of papers on machine learning for electronic design automation (ML-for-EDA) can rarely answer: is a reported gain a property of the model or of the evaluation? Predictors of routability, design-rule violations and timing \cite{xie2018routenet} are compared on shared datasets such as CircuitNet and EDALearn \cite{pan2024edalearn}, often on one split and one realization of the labels; CircuitNet has been used, e.g., for congestion, IR-drop and routability--timing models \cite{hu2026verihgn,zhao2025pdnnet,jiang2023accel}. Three properties of the evaluation can produce a difference on their own. A feature may be computed after the stage at which the model claims to operate (\emph{stage leakage}). CircuitNet's reference task for design-rule-check (DRC) hotspots takes global-routing congestion maps as inputs, which suits a post-global-routing predictor but not a placement-stage one. Knob sweeps over a few register-transfer-level (RTL) designs produce many samples with the same placement, so a random split rewards memorization (\emph{duplicate leakage}). And EDA tools react to input perturbations that should not matter \cite{kahng2002noise,chan2020noise}, so a smaller margin is not robust (\emph{noise-floor violation}).

None of these concerns is new: leakage is a documented cause of irreproducible ML-based science \cite{kaufman2011leakage,kapoor2023leakage}, the inherent noise of EDA tools has been measured since Kahng and Mantik \cite{kahng2002noise}, and the latest CircuitNet release partitions its data at the source level \cite{wang2026circuitnet3}. What ML-for-EDA lacks, to our knowledge, is an \emph{instrument} that takes an evaluation as its authors describe it, checks it mechanically, and measures how much each failure mode moves the numbers.

Our key observation is that EDA makes all three questions mechanically checkable, because its data generator is a staged, re-runnable program. The order of flow stages defines feature availability, so stage leakage reduces to a provenance check against a stage ontology. Input hashing finds the duplicates of knob sweeps, and the exposed share of a test set follows from class sizes before training. Re-running the label generator on immaterially perturbed inputs makes the noise floor a measured quantity to test a claimed margin against.

\LA{} implements these checks as three auditors: L1 for stage provenance, L2 for duplicates and splits, and L3 for the noise floor. We apply it to a public dataset and to our own predictors and flow runs; the audit targets evaluation protocols, not published models. We establish the following.
\begin{itemize}
\item \emph{Duplicate exposure is a property of data and split that is known before training, and on CircuitNet-N14 it is large.} Part of it is a coincidence that the documented twin pairing misses, and a closed-form expression predicts the exposure of random and name-grouped splits from class sizes (Sections~\ref{sec:exposure}, \ref{sec:rq1}, \ref{sec:rq2}).
\item \emph{Stage admissibility is decidable from a flow-stage ontology, and a feature it flags can inflate a trained predictor as much as duplicate exposure does at the design level and far more at the map level.} On OpenROAD-flow-scripts (ORFS), one global-route metric raises the leave-one-design-out $R^2$ of a ``pre-route'' wirelength predictor from 0.595 to 0.947 (Sections~\ref{sec:stage}, \ref{sec:rq3}, \ref{sec:orfsl1}).
\item \emph{In our OpenROAD runs, identical reruns are bit-identical, so the noise floor must be measured by perturbing the input; on sky130hd it lies above most quality-of-results (QoR) changes of 1--3\%.} Of 69 such single-run ORFS changes, 39 cannot be distinguished, at the 5\% level, from a $\pm0.5\%$ clock-period jitter (30 of 38 on sky130hd, 23 of them also from a placement-density jitter). The deciding test applies Berger's intersection--union principle \cite{berger1982iut} and has an asymptotic level guarantee (proof sketch; Sections~\ref{sec:noise}, \ref{sec:orfs}, \ref{sec:miniflow}).
\item \emph{The checks condense into a reporting standard:} a twelve-item checklist that gives the recommendations of the ML EDA Commons \cite{chhabria2025commons} and of REFORMS \cite{kapoor2024reforms} an operational form for EDA (Section~\ref{sec:checklist}).
\end{itemize}
The evidence is a five-design CircuitNet-N14 subset with commercial-tool labels, compact predictors, ORFS clock-jitter pools of 12 designs on three platforms, with knob changes on five and density jitter on six of them, and a research flow that emulates tool noise where learned predictors are compared. No commercial-flow noise floor is measured (Section~\ref{sec:threats}).

\section{Background and Related Work}
\textbf{Leakage and feature legitimacy.} Kaufman et al.\ formalized leakage as the use of information that would not be available at deployment \cite{kaufman2011leakage}. Kapoor and Narayanan documented it across scientific fields and proposed model-info sheets that state the availability of every feature \cite{kapoor2023leakage}, and REFORMS later gave a consensus-based reporting checklist \cite{kapoor2024reforms}. In EDA, stage leakage is listed among the open problems of graph neural networks \cite{kim2026gnn} but not checked. We adopt the deployment-availability notion unchanged; L1 contributes the flow-stage ontology that defines availability in EDA and a checker for it.

\textbf{Duplicates and split hygiene.} Duplicates across a split inflate test scores for code \cite{allamanis2019dup}, and blocked cross-validation is required whenever samples share structure \cite{roberts2017cv}. In EDA, keeping related samples on one side of a split is known practice: CircuitNet 3.0 partitions at the source level and keeps augmented variants of test sources out of training and validation \cite{wang2026circuitnet3}.\footnote{Repository: \url{https://github.com/sklp-eda-lab/iclr-circuitnet_3.0} (unreviewed).} This policy governs new data. For CircuitNet-N14, introduced with CircuitNet 2.0 \cite{jiang2024circuitnet2}, we found no report of how many distinct inputs it contains or how much exposure its common splits carry. We therefore claim not design-family leakage but the audit of N14, a closed-form expression that predicts a split's exposure from class sizes, and the measured inflation; the L2 detector's components are standard.

\textbf{Tool noise and significance.} The premise of L3 belongs to Kahng and co-workers. Kahng and Mantik studied the mismatch between incremental optimizers and instance perturbations \cite{kahng2000mismatch} and measured the \emph{inherent noise} of EDA tools under semantically equivalent or negligibly perturbed inputs \cite{kahng2002noise}. Jeong and Kahng exploited the resulting chaos by multi-run sampling \cite{jeong2010chaos}, and Chan, Kahng and Woo framed routed-wirelength noise in commercial flows as a \emph{noise floor} that lower-bounds prediction error \cite{chan2020noise}. Liang et al.\ model the noise inside a DRC predictor \cite{liang2022stochastic}, but to our knowledge no test of whether a claimed improvement exceeds it exists; two recent efforts come close. Hou and Pan measure rates of unsupported improvement with design-cluster bootstrap intervals for evaluators of RTL generated by large language models \cite{hou2026rtl}. An ORFS continuous-integration study takes agreement in sign across designs as evidence of a real change.\footnote{\url{https://github.com/The-OpenROAD-Project/bazel-orfs/pull/981} (unreviewed).} L3 tests a measured difference against a floor from nuisance-perturbed reruns and combines its tests by Berger's intersection--union principle \cite{berger1982iut} unchanged. Specific to EDA are the two null hypotheses, one conditional on the benchmark designs and calibrated to the floor, the other over designs.

\textbf{Critiques and reporting standards.} Re-examination of EDA benchmarks has precedents in the dissection of a lithography-hotspot benchmark \cite{reddy2019hotspot} and in the multi-seed assessment of reinforcement learning for macro placement \cite{cheng2026macro}. METRICS2.1 made metric collection in OpenROAD systematic \cite{jung2021metrics,ajayi2019openroad}, OpenROAD underlies ML-EDA infrastructure and an open dataset of per-stage QoR metrics \cite{chhabria2024circuitops,shrestha2024edaschema}, and the ML EDA Commons sets the agenda of shared standards and reproducibility \cite{chhabria2025commons}, which the checklist of Section~\ref{sec:checklist} operationalizes. Model security (e.g.\ extraction \cite{chang2023rethink}) is a separate concern.

\section{Problem Formulation}\label{sec:problem}
Each failure mode maps to one property that can be checked from an evaluation's ingredients without retraining: two are decidable, the third is a measured floor to test a margin against.

\subsection{Stage Admissibility}\label{sec:stage}
Whether a feature is legitimate depends on when the flow produces it. Let $\mathcal{S}=\{\stg{netlist}\prec\stg{floorplan}\prec\stg{placement}\prec\stg{cts}\prec\stg{eGR}\prec\stg{GR}\prec\stg{DR}\prec\stg{signoff}\}$ be the totally ordered set of flow stages, where CTS is clock-tree synthesis, eGR the post-placement trial (early global) route, \stg{GR} global routing and \stg{DR} detailed routing. ORFS has no separate trial-route step and CircuitNet no CTS features, so the relative order of \stg{cts} and \stg{eGR} never matters in our data. Every feature $f$ and label $y$ has a \emph{provenance} $\sigma(\cdot)\in\mathcal{S}$: the earliest stage whose outputs determine its value. A study declares a feature set $F$, a label $y$ and a \emph{claimed prediction stage} $c$, the stage after which the model is meant to be invoked.

\begin{definition}[Stage admissibility]
$F$ is admissible for $(y,c)$ iff $c\prec\sigma(y)$ and $\sigma(f)\preceq c$ for all $f\in F$. Let $\bar\sigma(F)=\max_{f\in F}\sigma(f)$. The supported claim of $F$ is $c^\star(F)=\bar\sigma(F)$ if $\bar\sigma(F)\prec\sigma(y)$, and is undefined otherwise.
\end{definition}

An inadmissible $F$ does not make a model wrong; the model answers a later-stage question. A DRC predictor fed GR congestion is a legitimate \emph{post-GR} predictor ($c^\star=\text{GR}\prec\text{DR}$) and must be reported and compared at stage $c^\star$.

\subsection{Duplicate Exposure}\label{sec:exposure}
The second property measures how much of a test set could be answered by lookup. Let $\kappa(x_i,x_j)\in[-1,1]$ be a similarity on inputs with $\kappa=1$ for identical inputs. The \emph{$\tau$-duplicate graph} $G_\tau$ connects $i,j$ iff $\kappa(x_i,x_j)\ge\tau$ or their input tensors hash equally. A split $\pi$ maps samples to folds.

\begin{definition}[Exposure]
The exposure of a split $\pi$ is the fraction of samples with a $\tau$-duplicate in their training set,
\[
E_\tau(\pi)=\frac{1}{N}\sum_i \mathbf{1}\left[\exists j:\pi(j)\neq\pi(i),\ (i,j)\in G_\tau\right].
\]
\end{definition}
Exposure involves no model and is known before training.

\begin{proposition}[Closure]\label{prop:closure}
If $\pi$ is constant on every connected component of $G_\tau$, then $E_\tau(\pi)=0$.
\end{proposition}
\begin{proof}
An edge $(i,j)$ of $G_\tau$ lies in one component, so $\pi(i)=\pi(j)$: no sample has a $\tau$-duplicate in another fold.
\end{proof}

\begin{proposition}[Exposure of random and coarse-grouped splits]\label{prop:exposure}
Let the exact-duplicate classes have sizes $m_1,\dots,m_G$. Let a grouping assign to folds units that split each class $g$ into $u_g$ units ($u_g=m_g$ for a random split). If units receive independent uniform fold labels in $\{1,\dots,K\}$, a member of class $g$ is exposed with probability $1-K^{-(u_g-1)}$, and
\begin{equation}\label{eq:exposure}
\mathbb{E}[E_1(\pi)]=\frac{1}{N}\sum_{g=1}^{G} m_g\left(1-K^{-(u_g-1)}\right).
\end{equation}
\end{proposition}
\begin{proof}
A sample is unexposed iff all other $u_g-1$ units of its class share its unit's fold, which has probability $K^{-(u_g-1)}$ under independent uniform labels. Linearity of expectation gives \eqref{eq:exposure}. Practical grouped $K$-fold implementations balance fold sizes instead; the formula is then an approximation, checked empirically in Section~\ref{sec:rq1}.
\end{proof}

A grouping protects only against the duplicates it knows about: CircuitNet-N14's documented twin pairing leaves residual exposure in every class that holds more than one twin pair (Section~\ref{sec:rq1}). An elementary identity, whose terms can be read off any evaluation, links exposure to inflation.

\begin{proposition}[Exposure decomposition]\label{prop:decomp}
For any per-sample score $S_i$ and split $\pi$, $\bar S=(1-E)\bar S_u+E\bar S_e$, where $\bar S_u$ and $\bar S_e$ are the mean scores of unexposed and exposed samples. A 1-NN memorizer that retrieves an exact duplicate achieves $\bar S_e=\overline{S(y_{\mathrm{dup}},y)}$, the mean score of the label of a duplicate input against the sample's own label, i.e., the agreement of the tool with itself on duplicate inputs. If also the unexposed samples of $\pi$ score on average like the samples of a closed split ($\bar S_u=\bar S_{\mathrm{closed}}$, an assumption, not a consequence), the inflation of $\pi$ over the closed split equals $E\cdot(\bar S_e-\bar S_u)$.
\end{proposition}

\subsection{Noise Floor}\label{sec:noise}
The third property asks whether a claimed improvement would survive a nuisance-perturbed rerun of the label-generating tool. Let $i=1,\dots,n$ index evaluation units (designs) and $r=1,\dots,R_i$ index label replicates. A replicate is obtained by re-running the label-producing stage on a \emph{nuisance-perturbed} input: an input that differs from the original only in a way the evaluation should be invariant to, such as a $\pm0.5\%$ clock-period jitter, a slight shift of a placement-density setting, or a renaming or reordering of instances \cite{kahng2002noise}. The perturbation is essential whenever a tool reproduces its output exactly on identical inputs, as OpenROAD did in our runs (Section~\ref{sec:identical}): identical reruns then carry no noise information and would give $\hat\eta=0$. For predictors $A,B$ with a per-unit score $S$ (higher is better), let $D_i^{(r)}=S(B,y_i^{(r)})-S(A,y_i^{(r)})$, and assume
\begin{equation}\label{eq:model}
D_i^{(r)}=\Delta_i+e_i^{(r)},\quad \mathbb{E}e_i^{(r)}=0,\quad \operatorname{Var}e_i^{(r)}=\sigma_i^2,
\end{equation}
with $e$ independent across $i$ and $r$. A paper typically reports $\Dbar=\frac1n\sum_iD_i^{(1)}$ from one realization. Its \emph{noise floor} is $\eta$, where $\eta^2=\operatorname{Var}(\Dbar\mid\Delta)=n^{-2}\sum_i\sigma_i^2$: the spread of the claimed improvement under a nuisance-perturbed rerun.

\begin{proposition}[Noise-floor test]\label{prop:nf}
Assume \eqref{eq:model}, $R_i\ge2$, $\sup_i\mathbb{E}|e_i|^4<\infty$, and $\liminf n^{-1}\sum\sigma_i^2>0$. Let $s_i^2$ be the unbiased replicate variance of $D_i^{(\cdot)}$ and $\hat\eta^2=n^{-2}\sum_is_i^2$. Then: (a) $\mathbb{E}\hat\eta^2=\eta^2$; (b) under $H_0^c:\Dlt=\frac1n\sum\Delta_i\le0$, $\limsup_n\Pr(\Dbar>z_{1-\alpha}\hat\eta)\le\alpha$; (c) if $T_p$ is any level-$\alpha$ test of $H_0^p:\mathbb{E}\Delta\le0$ over units, the procedure that rejects iff both the test in (b) and $T_p$ reject is an asymptotic level-$\alpha$ test of $H_0^c\cup H_0^p$; (d) under a flat prior on $\Dlt$ and the normal approximation, the probability that an independent nuisance-perturbed rerun yields an improvement of the same sign is $p_{\mathrm{rep}}=\Phi\big(|\Dbar|/(\sqrt2\,\eta)\big)$.
\end{proposition}
\noindent\emph{Proof sketch.} (a) $\mathbb{E}s_i^2=\sigma_i^2$ and linearity. (b) $(\Dbar-\Dlt)/\eta=\sum_ie_i^{(1)}/\sqrt{\sum\sigma_i^2}\Rightarrow\mathcal{N}(0,1)$ by Lyapunov's CLT (bounded fourth moments, variance sum of order $n$). The bounded fourth moments also give $\operatorname{Var}(s_i^2)\le C$, so $n^{-1}\sum(s_i^2-\sigma_i^2)\to0$ in probability, i.e.\ $\hat\eta/\eta\to1$. Under $H_0^c$, $-\Dlt/\eta\ge0$, so $\Pr(\Dbar>z_{1-\alpha}\hat\eta)\le\Pr\big((\Dbar-\Dlt)/\eta>z_{1-\alpha}\hat\eta/\eta\big)\to1-\Phi(z_{1-\alpha})=\alpha$ by Slutsky's lemma; the bound holds even when $\Dlt$ varies with $n$. (c) Berger's intersection--union theorem \cite{berger1982iut}: if each component test has level $\alpha$ for its own null, rejecting only when all reject has level $\alpha$ for the union of the nulls. Here ``level'' is meant in each test's own model: conditional on $\Delta$ for every $\Delta$ in $H_0^c$, and unconditional for every population of designs in $H_0^p$; the rejection probability of the IUT is bounded by that of the component test whose null holds. (d) The posterior is $\Dlt\mid\Dbar\sim\mathcal{N}(\Dbar,\eta^2)$, and a new realization satisfies $\bar D^{(2)}\mid\Dbar\sim\mathcal{N}(\Dbar,2\eta^2)$.

We call the test in (b) the \emph{noise-floor $z$-test} (\nfz) and the procedure in (c) the \emph{intersection--union test} (IUT). $H_0^c$ concerns the fixed benchmark designs (a ``conditional'' claim) and $H_0^p$ the population of designs; a reported gain should survive both, as (c) requires. Both guarantees are asymptotic in $n$ and proved in sketch; Section~\ref{sec:threats} discusses our sample sizes and the replicate exchangeability that \eqref{eq:model} presumes.

When each configuration is run once (one base and one changed run per design), the same construction applies with $\sigma_i^2$ replaced by $2\sigma_i^2$, as both runs are nuisance draws. For a single design, the check is a $t$ prediction interval of the changed run against its nuisance pool (Section~\ref{sec:singlerun}). The unit of analysis matters too. Many papers test at tile or layout level, but when $m$ layouts of a design share a design-level effect with intra-class correlation $\rho$, $\operatorname{Var}(\bar x)=\frac{\sigma^2}{m}[1+(m-1)\rho]$, so a layout-level test overstates the effective sample size by the design effect $1+(m-1)\rho$. L3 therefore requires a declared unit with every score; it does not check that the unit is the design.

\section{The \LA{} Tool}\label{sec:tool}

\begin{algorithm}[!t]
\caption{L1 provenance check}\label{alg:l1}
\begin{algorithmic}[1]
\Require features $F$, label $y$, claim $c$, ontology $\hat\sigma$
\State \textbf{if} $c\succeq\hat\sigma(y)$ \textbf{then} report \textsc{leak} (claim not before label)
\For{$f\in F$}
\State $\ell\gets\hat\sigma(f)$ (registry $\to$ pattern $\to$ \textsc{unknown})
\State \textbf{if} $f=y$ \textbf{then} \textsc{leak} (R3: label artifact)
\State \textbf{else if} $\ell=\textsc{unknown}$ \textbf{then} \textsc{warn} (R4)
\State \textbf{else if} $\ell\succeq\hat\sigma(y)$ \textbf{then} \textsc{leak} (R1)
\State \textbf{else if} $\ell\succ c$ \textbf{then} \textsc{leak} (R2)
\State \textbf{else if} $\ell=c\succ\textsc{placement}$ \textbf{then} \textsc{note} (R5: needs a $c$-stage run)
\EndFor
\State \Return verdicts, supported claim $c^\star(F)$ (Def.~1)
\end{algorithmic}
\end{algorithm}

\begin{algorithm}[!t]
\caption{L2 duplicate clustering and split}\label{alg:l2}
\begin{algorithmic}[1]
\Require inputs $\{x_i\}$, names, threshold $\tau$, folds $K$
\State $\mathcal{E}\gets\{(i,j):\mathrm{hash}(x_i)=\mathrm{hash}(x_j)\}$
\State $h_i\gets\mathrm{embed}(x_i)$; add $(i,j)$ to $\mathcal{E}$ if $\max_{\gamma\in D_4}\langle h_i,\gamma h_j\rangle\ge\tau$ \Comment{blocked $N\times N$}
\State optionally add name-group and WL edges
\State $C\gets$ connected components of $(\{1..N\},\mathcal{E})$ \Comment{union--find}
\State assign clusters to folds, largest first, to the lightest fold
\State \Return clusters, folds, exposure of a given split
\end{algorithmic}
\end{algorithm}

\LA{} implements one auditor per property of Section~\ref{sec:problem}, as a Python package and command-line tool that depends only on numpy, scipy and pandas. L1 and L3 signal a violation through their exit status and can gate a continuous-integration job; L2 writes a table of clusters and folds.

\subsection{L1: Feature Provenance}\label{sec:l1}
L1 decides Definition~1 for a declared feature list, label and claimed stage, using an estimate $\hat\sigma$ of every provenance. A \emph{registry} maps known feature names to stages in $\mathcal{S}$. It covers all 16 CircuitNet routability channels (Table~\ref{tab:channels}) and all MiniFlow per-stage metrics and checkpoint maps, with MiniFlow's timing metrics registered as GR-stage because its static timing analysis runs on routed topologies; users can extend it. For ORFS it is built from step-qualified metric keys (Section~\ref{sec:orfsl1}). Unregistered names fall back to an ordered list of regular expressions (late stages first), and unresolved features raise a \textsc{warn}. Algorithm~\ref{alg:l1} lists the rules.

Because names can be wrong or absent, as when a dataset ships anonymized channels, L1 has a \emph{content} mode. Given maps of the audited features and reference maps with known stages for the same samples, it scores each feature--reference pair by the sample median of $|r(\phi(f_n),\phi(g_n))|$, with $r$ the Pearson correlation and $\phi$ a $3\times3$ box blur and per-sample standardization, which makes the score invariant to affine rescaling and insensitive to mild filtering. The package is conservative: a feature receives the \emph{latest} stage among references scoring at least $\tau_c$ (default 0.9), or is reported unmatched. Section~\ref{sec:rq5} instead uses the best match and $\tau_c=0.8$.

If $\hat\sigma=\sigma$ on $F\cup\{y\}$, Algorithm~\ref{alg:l1} reports no \textsc{leak} iff $F$ is admissible for $(y,c)$: line~1 fires iff $c\succeq\sigma(y)$, and, given $c\prec\sigma(y)$, R1 ($\sigma(f)\succeq\sigma(y)$) or R2 fires iff $\sigma(f)\succ c$, as $\mathcal{S}$ is totally ordered; R3 is a case of R1, R4 cannot occur, and R5 is a note. The guarantee is only as good as the ontology.

\subsection{L2: Duplicates and Design Families}\label{sec:l2}
L2 fuses up to four kinds of evidence into one graph and returns its connected components as \emph{duplicate clusters} (Algorithm~\ref{alg:l2}); the command-line tool fuses the first three. \emph{Exact hashes} (SHA-1) join identical inputs: our experiments hash each raw channel at the full stored resolution, and the command-line tool hashes each sample of the array it is given, cast to half precision. \emph{Perceptual embeddings} join near-identical ones: each input channel is min--max normalized per sample, area-pooled to $s\times s$, centered, concatenated and $\ell_2$-normalized. Similarity is the cosine maximized over the dihedral group $D_4$ (flips and $90^\circ$ rotations). The package defaults are $s=16$ and $\tau=0.98$; a variant with $s=8$ and $5\times5$ pre-smoothing (Section~\ref{sec:rq5}) is not a package option. \emph{Configuration names} are parsed by CircuitNet's naming scheme, which allows grouping by any knob subset. \emph{Netlist fingerprints} are name-stripped Weisfeiler--Lehman (WL) subtree histograms \cite{shervashidze2011wl} on the bipartite cell--net graph, with cell functions and IOs as node labels, compared by cosine.

L2 then assigns whole clusters to folds with a balanced greedy grouped $K$-fold, which has zero $\tau$-exposure by Proposition~\ref{prop:closure}. A package function measures the exposure of a given split; our scripts compute the prediction of Proposition~\ref{prop:exposure}.

\subsection{L3: Noise Floor}\label{sec:l3}
L3 takes a table with one score per unit, replicate and model (Algorithm~\ref{alg:l3}). It returns $\Dbar$, $\hat\eta$, the \nfz{} statistic and $p$-value, design-level one-sided paired-bootstrap \cite{efron1979bootstrap} ($10^4$ resamples) and Wilcoxon signed-rank \cite{wilcoxon1945} $p$-values on replicate-averaged unit differences, and the IUT decision of Proposition~\ref{prop:nf}(c). It also reports the fraction of replicates whose mean improvement has the opposite sign. Its $p_{\mathrm{rep}}$ is computed for the declared orientation ($B$ over $A$) and equals the value of Proposition~\ref{prop:nf}(d) when $\Dbar\ge0$. With one label realization per sample, as in CircuitNet, $\hat\eta$ must come from an external nuisance-perturbation study (Sections~\ref{sec:orfs}, \ref{sec:miniflow}), and its transfer across tools is a stated assumption. For one run per configuration, L3 provides single-run counterparts: the floor of a nuisance pool as its coefficient of variation (CV), optionally detrended against the perturbation; a prediction-interval test of one run against the pool; the resulting minimum detectable improvement (MDI), the smallest difference that the test declares significant; and the IUT over designs.

\section{Experimental Design}\label{sec:design}
No single substrate exercises all three auditors. CircuitNet-N14, described here, carries the L1 and L2 studies but has one label realization per sample; for L3 we use ORFS runs under controlled input perturbations (Section~\ref{sec:orfs}) and MiniFlow, whose router can be re-run on a fixed placement (Section~\ref{sec:miniflow}).

\begin{algorithm}[!t]
\caption{L3 noise-floor-adjusted comparison}\label{alg:l3}
\begin{algorithmic}[1]
\Require scores $S_A,S_B\in\mathbb{R}^{n\times R}$ (units $\times$ replicates), $\alpha$
\State $D\gets S_B-S_A$; $\Dbar\gets$ mean of column 1; $\hat\eta\gets\sqrt{\sum_is_i^2}/n$
\State $p_{\mathrm{nf}}\gets1-\Phi(\Dbar/\hat\eta)$
\State $\bar D_i\gets$ row means; $p_{\mathrm b},p_{\mathrm w}\gets$ paired bootstrap, Wilcoxon on $\{\bar D_i\}$
\State \Return \textsc{above-floor} iff $\max(p_{\mathrm{nf}},p_{\mathrm b},p_{\mathrm w})<\alpha$; also $p_{\mathrm{rep}}$
\end{algorithmic}
\end{algorithm}

\begin{table}[!t]
\caption{CircuitNet-N14 routability channels and their L1 stages (Innovus flow); the reference DRC task takes a GR-stage input.}\label{tab:channels}
\centering\footnotesize
\begin{tabular}{@{}p{3.3cm}lp{2.8cm}@{}}
\toprule
Channel(s) & Stage & Role in CircuitNet reference tasks\\
\midrule
macro\_region, cell\_density, RUDY$\times$5 & \stg{place.} & congestion and DRC inputs\\
eGR\_\{h,v\}\_\{overflow,\allowbreak util\} & \stg{eGR} & DRC inputs (overflow)\\
GR\_\{h,v\}\_overflow & GR & congestion label; DRC \emph{input}\\
GR\_\{h,v\}\_util & GR & ---\\
DRC\_all & DR & DRC label\\
\bottomrule
\end{tabular}
\end{table}

\subsection{Data, Tasks and Feature Sets}\label{sec:data}
\textbf{Data.} We use the five CircuitNet-N14 \cite{jiang2024circuitnet2} routability archives public on Hugging Face (Vortex-small 96 samples, nvdla-small 96, openc910-1 96, Vortex-large 74, zero-riscy 3,456; 3,818 in total), whose labels come from a commercial flow. Each sample has 16 channels, which we resize to $256^2$ following CircuitNet's preprocessing \cite{chai2023circuitnet} (bicubic for features and congestion, area interpolation for DRC) and then area-pool to $64^2$ for the perceptual embedding and to $32^2$ for model training, for a CPU-only budget. Sample names encode the design and six knobs: clock frequency, macro-placement id (\texttt{mp}), utilization, aspect ratio, power-mesh id and filler-insertion stage (\texttt{fi}). Two samples that differ only in \texttt{fi} (\texttt{ap}/\texttt{ar}, read as fillers inserted after placement or routing) form a documented \emph{twin pair}. Three samples without a DRC map are excluded from DRC metrics.

\textbf{Tasks.} For \emph{congestion}, the label is the per-sample min--max of $\text{GR}_h+\text{GR}_v$ overflow (CircuitNet's definition). Hotspots are the tiles in the top decile of the sample's own raw summed-overflow map, restricted to tiles with nonzero overflow, and the F1 score compares the predicted with the true top decile (F1@10\%). An absolute threshold would be degenerate at $32^2$: after area pooling, only 0.01\% of tiles exceed 0.05 and fewer than 1\% exceed 0.01. The design-level scalar is $\log(1+\text{total GR overflow})$. For \emph{DRC}, the label is $\log(1+\mathrm{clip}(\mathrm{DRC},0,200))/\log201$, a log transform that replaces CircuitNet's linear scaling because the DRC counts are heavy-tailed; hotspots are tiles with any violation, and the scalar is $\log(1+\#\text{DRC-hotspot tiles})$.

\textbf{Feature sets.} $P$ uses placement-only channels: CircuitNet's congestion inputs \{macro\_region, RUDY, RUDY\_pin\} for congestion, where RUDY is the rectangular uniform wire density \cite{spindler2007rudy}, and CircuitNet's DRC inputs without routing maps for DRC. $\mathit{PE}$ adds eGR maps: all four (eGR\_\{h,v\}\_\{overflow,util\}) for congestion, but for DRC only the two of CircuitNet's DRC input set, eGR\_\{h,v\}\_overflow. $\mathit{PEG}$ adds GR maps: for DRC GR\_\{h,v\}\_overflow, which makes $\mathit{PEG}$ exactly CircuitNet's reference DRC input set; for congestion the same-stage GR\_\{h,v\}\_util maps, which replace the two eGR utilization maps.

\subsection{Predictors}\label{sec:predictors}
The predictors differ in how much they can memorize. The \emph{1-NN memorizer} copies the label map of the training sample nearest in the L2 embedding. The main trained predictor is a \emph{tile GBDT}, a histogram gradient-boosted decision-tree regressor applied per tile (120 rounds, 31 leaves, learning rate 0.1). Its per-tile features are each input channel's value, its $3\times3$ and $7\times7$ means, the per-sample channel mean and maximum, and three coordinate features (row, column, distance to the die edge). It is trained on 48 random tiles per training sample, and the F1 threshold is chosen on training tiles only. A design-level scalar regressor (300 rounds, 15 leaves) uses the per-channel mean, standard deviation, maximum, $q_{0.9}$ and a $4\times4$ pooled map. A \emph{compact} convolutional neural network (CNN), a three-level U-Net (width 16, BatchNorm, sigmoid output; 8 epochs, AdamW, one-cycle schedule, flip augmentation), is trained for the placement-only map tasks under the random and L2-exact splits only (about 15\,min per fold on a CPU).

\subsection{Split Regimes, Metrics and Statistics}\label{sec:regimes}
We compare six regimes, five-fold except the last. \emph{Random} assigns folds per sample. \emph{Pair} groups by twin pair. \emph{Config} groups by (design, \texttt{mp}, utilization, aspect ratio), keeping all frequency, power-mesh and \texttt{fi} variants of a floorplan together. \emph{L2-exact} groups by the L2 classes of bit-identical inputs, the duplicate-free reference. \emph{L2-near} groups by the L2 clusters at $\tau=0.99$, which join the exact classes with the near-duplicate pairs of the unsmoothed $16\times16$, $D_4$-invariant embedding. \emph{LOFO} (leave-one-family-out) holds out one family.

The \emph{exposure} of a regime characterizes the split independently of any model; the \emph{memorizer's score} measures how much of a split's score is available by lookup alone. For trained models, leakage and family shift act most strongly on the \emph{design-level Spearman correlation} $\rho_s$ of the scalar predictor across samples and least on the tile-level metrics (per-sample map SSIM \cite{wang2004ssim} with window 7, per-sample tile area under the ROC curve (AUC), pooled hotspot F1). Confidence intervals are 95\% cluster-bootstrap intervals (2,000 resamples) over the L2 clusters at $\tau$=0.99, so that duplicated samples are never treated as independent. Paired regime differences are taken per sample against L2-exact with the same seed; a seed fixes the folds, the tile subsample and the models' random state.

\section{Results on CircuitNet-N14}\label{sec:results}
\subsection{RQ1: How Much Duplication Is in the Benchmark?}\label{sec:rq1}
The subset contains far fewer distinct inputs than samples, and part of the duplication is undocumented. L2 reduces the 3,818 samples to 1,484 classes whose placement and eGR input channels are bit-identical. The documented twin structure explains most of the reduction: of the 1,909 twin pairs, 1,902 (99.6\%) fall into one class, and the other 7 are nvdla-small pairs whose macro\_region maps differ. The rest is a coincidence that sample names do not reveal. In zero-riscy, every configuration with $\texttt{mp}=1$ has bit-identical inputs to the configuration with $\texttt{mp}=3$ and the same remaining knobs (864 of 864 pairs). Apart from the seven differing pairs, every class therefore has two or four members (432 classes of four). Their labels agree about as often as those of twins (GR overflow maps identical in 94.4\% vs.\ 92.6\%, DRC maps in 81.9\% vs.\ 85.5\%). Merging the exact classes with the twin relation gives 1,477 clusters (1,045 of size two and 432 of size four), the exchangeable units of our companion conformal-calibration study \cite{companion2026conformal}; at $\tau$=0.99 the perceptual graph merges the exact classes into 1,333 clusters, the largest with 48 samples.

\begin{figure*}[!t]
\centering
\includegraphics[width=\textwidth]{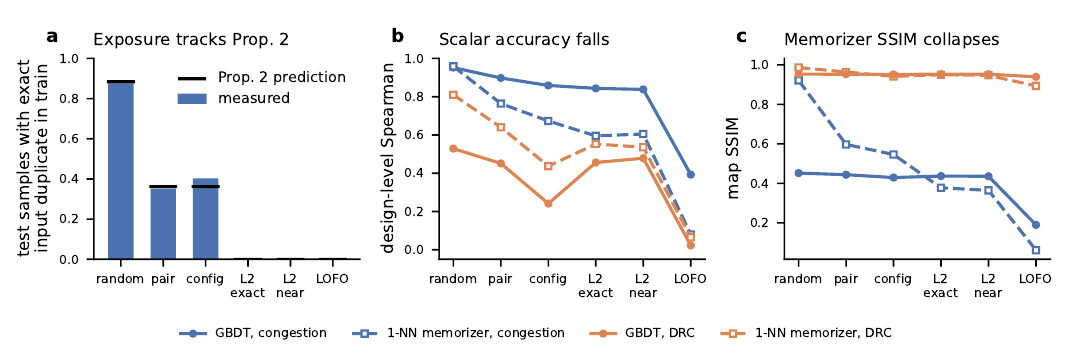}
\caption{Duplicate exposure on CircuitNet-N14 is predictable from class sizes, and a lookup predictor profits from it far more than a trained one ($N$=3,818; placement-only inputs; seed 0). (a) Test samples with an exact input duplicate in training; ticks: Prop.~\ref{prop:exposure}. (b) Design-level Spearman correlation of the scalar predictors; solid: GBDT, dashed: 1-NN memorizer. (c) Per-sample map SSIM, same encoding.}
\label{fig:exposure}
\end{figure*}

Every common split therefore leaves a large share of the test set exposed, by an amount Proposition~\ref{prop:exposure} predicts from class sizes alone (Fig.~\ref{fig:exposure}a, Table~\ref{tab:regimes}). A random five-fold split exposes 87.5\% of samples to an exact duplicate (predicted 88.4\%). Grouping by twin pair lowers this only to 35.2\% (predicted 36.2\%) and grouping by floorplan knobs to 40.2\% (predicted 36.2\%; the independence approximation is coarser for the 104 config groups of 6--48 samples), because neither joins $\texttt{mp}=1$ with $\texttt{mp}=3$. Under either grouping only the four-member classes can be exposed, so exposure cannot exceed their share, $1{,}728/3{,}818=45.3\%$, and the measured config value lies between the independence prediction and this bound. Among in-distribution regimes, only L2 reaches zero (Proposition~\ref{prop:closure}).

\begin{table*}[!t]
\caption{Exposure and accuracy under the six split regimes. Exposure reaches zero only under L2 and LOFO; the memorizer (Mem.) and the design-level congestion metrics fall with it, tile-level metrics hardly move. GBDT: tile model (SSIM, hotspot AUC, F1) and scalar model (Pearson, Spearman, $R^2$). Congestion F1 is F1@10\%; DRC F1 uses a threshold chosen on training tiles.}\label{tab:regimes}
\centering\footnotesize
\begin{tabular}{@{}lccccccccc@{}}
\toprule
Regime & Exposure & SSIM & AUC & F1 & Pearson & Spearman & $R^2$ & Mem.\ SSIM & Mem.\ Spearman\\
\midrule
\multicolumn{10}{@{}l}{\emph{Congestion, placement-only features ($P$)}}\\
random & 88\% & 0.452 & 0.875 & 0.395 & 0.971 & 0.952 & 0.943 & 0.921 & 0.958\\
pair (\texttt{fi} twins) & 35\% & 0.444 & 0.874 & 0.392 & 0.939 & 0.898 & 0.882 & 0.597 & 0.764\\
config & 40\% & 0.429 & 0.871 & 0.385 & 0.921 & 0.859 & 0.848 & 0.546 & 0.673\\
L2 exact & 0\% & 0.437 & 0.873 & 0.388 & 0.917 & 0.843 & 0.840 & 0.378 & 0.595\\
L2 near ($\tau$=.99) & 0\% & 0.436 & 0.873 & 0.389 & 0.912 & 0.838 & 0.832 & 0.365 & 0.605\\
LOFO & 0\% & 0.190 & 0.822 & 0.297 & 0.529 & 0.393 & -1.518 & 0.062 & 0.079\\
\multicolumn{10}{@{}l}{\emph{DRC, placement-only features ($P$)}}\\
random & 88\% & 0.953 & 0.863 & 0.514 & 0.747 & 0.529 & 0.556 & 0.986 & 0.810\\
pair (\texttt{fi} twins) & 35\% & 0.953 & 0.863 & 0.510 & 0.675 & 0.451 & 0.452 & 0.964 & 0.640\\
config & 40\% & 0.952 & 0.862 & 0.508 & 0.358 & 0.241 & 0.031 & 0.942 & 0.437\\
L2 exact & 0\% & 0.953 & 0.863 & 0.512 & 0.746 & 0.456 & 0.553 & 0.950 & 0.553\\
L2 near ($\tau$=.99) & 0\% & 0.953 & 0.861 & 0.513 & 0.738 & 0.478 & 0.543 & 0.947 & 0.536\\
LOFO & 0\% & 0.940 & 0.823 & 0.408 & 0.139 & 0.023 & -1.208 & 0.894 & 0.066\\
\bottomrule
\end{tabular}
\end{table*}

\subsection{RQ2: How Much Does Exposure Inflate Accuracy?}\label{sec:rq2}
The inflation depends on what the predictor can memorize and on the metric, from decisive to unmeasurable. The 1-NN memorizer is the upper end. Its congestion SSIM of 0.921 and design-level Spearman correlation of 0.958 under a random split fall to 0.378 and 0.595 under L2-exact (Fig.~\ref{fig:exposure}b,c): on a random split, a lookup table passes for a strong model.

For the GBDT, the inflation concentrates in the \emph{design-level} congestion metrics: the scalar's Spearman correlation falls from 0.952 (random) to 0.898 (pair) and 0.843 (L2-exact), and $R^2$ from 0.943 to 0.840. The paired Spearman difference between random and L2-exact is +0.108 [+0.097, +0.122] (95\% cluster-bootstrap interval, conditional on the trained models). The map-level metrics of the tile model, which sees only local context, hardly move: the paired SSIM difference is +0.0150 [+0.0133, +0.0168] and the AUC difference +0.0023 [+0.0016, +0.0029]. In terms of Proposition~\ref{prop:decomp}, exposed congestion samples of the random split have an SSIM of 0.456 against 0.427 for unexposed ones, a contrast partly confounded by family, as most exposed samples are zero-riscy. For the memorizer, $\bar S_u=0.378$ (L2-exact) and $\bar S_e=0.999$ (solved from the random split) predict a pair-split SSIM of 0.596, as measured (0.597); the config split falls short (0.546 vs.\ 0.628), a sign of the interpolation shift discussed below.

For DRC the tile SSIM of the GBDT is 0.952--0.953 in every in-distribution regime (Table~\ref{tab:regimes}) and does not discriminate between splits; the design-level inflation is smaller: the Spearman correlation is 0.529 (random) against 0.456 (L2-exact), +0.072 [+0.043, +0.104], with the Pearson correlation unchanged; the interval omits seed randomness. Five seeds, rerun with library versions that do not reproduce Table~\ref{tab:regimes} exactly (seed 0: +0.049), give $+0.060\pm0.008$ (mean $\pm$ s.d.; +0.049 to +0.070): the DRC inflation is stable in sign but uncertain in size by 0.02--0.03 (an October L2-exact seed scored 0.030 higher); the pair split (exposure 35.2\%) scores no higher than L2-exact (0.451, seed 0). For congestion the five seeds give $+0.108\pm0.003$ (Spearman) and $+0.0156\pm0.0004$ (SSIM). Even without exact duplicates, the DRC memorizer's Spearman correlation (0.553 L2-exact, 0.536 L2-near) exceeds the GBDT's (0.456, 0.478) and its SSIM is within 0.003: DRC scores are at lookup level, as the similarity continuum of Section~\ref{sec:rq5} suggests.

The compact CNN behaves like the tile GBDT at map level: its congestion SSIM is 0.412 (random) and 0.411 (L2-exact), with a paired difference of +0.0007 [-0.0020, +0.0033] (AUC: -0.0007 [-0.0020, +0.0006]). The absence of map-level inflation is thus not specific to trees, although the network is heavily under-trained. For DRC it did not train (hotspot AUC 0.504 and 0.553, near chance) and supports no conclusion.

\emph{Whether} a split leaks is thus a property of the data, to be reported as exposure whatever the inflation; \emph{how much} the leak inflates a score depends on model and metric. Exposure also differs from distribution shift: the \emph{config} regime still has an exposure of 40.2\%, yet its DRC scalar Spearman correlation (0.241) is the lowest of all in-distribution regimes, because holding out entire floorplans is an interpolation-shift test.

\begin{table}[!t]
\caption{GBDT accuracy by feature set. The same-stage GR input ($\mathit{PEG}$, congestion) gives the largest in-distribution gain and supports no claim. ``Supported'': L1's supported claim $c^\star$; $\rho_s$: design-level Spearman correlation.}\label{tab:features}
\centering\footnotesize
\setlength{\tabcolsep}{3pt}
\begin{tabular}{@{}llcccccc@{}}
\toprule
 & & \multicolumn{3}{c}{L2 exact} & \multicolumn{3}{c}{LOFO}\\
\cmidrule(lr){3-5}\cmidrule(l){6-8}
Features & Supported & AUC & $\rho_s$ & $R^2$ & AUC & $\rho_s$ & $R^2$\\
\midrule
\multicolumn{8}{@{}l}{\emph{Congestion (GR overflow)}}\\
$P$ (placement) & \stg{place.} & 0.873 & 0.843 & 0.840 & 0.822 & 0.393 & -1.518\\
$\mathit{PE}$ (+eGR) & \stg{eGR} & 0.902 & 0.859 & 0.861 & 0.855 & 0.503 & -0.638\\
$\mathit{PEG}$ (+GR) & none (R1) & 0.952 & 0.957 & 0.951 & 0.938 & 0.368 & -1.810\\
\multicolumn{8}{@{}l}{\emph{DRC (DR)}}\\
$P$ (placement) & \stg{place.} & 0.863 & 0.456 & 0.553 & 0.823 & 0.023 & -1.208\\
$\mathit{PE}$ (+eGR) & \stg{eGR} & 0.863 & 0.459 & 0.551 & 0.828 & 0.032 & -1.335\\
$\mathit{PEG}$ (+GR) & GR & 0.861 & 0.453 & 0.523 & 0.825 & 0.052 & -1.304\\
\bottomrule
\end{tabular}
\end{table}

\subsection{RQ3: What Does a Stage-Inadmissible Feature Buy?}\label{sec:rq3}
The largest gain of the trained predictor comes from a feature that the label's own stage produces (Table~\ref{tab:features}). L1 classifies $\mathit{PE}$ as a post-eGR feature set and $\mathit{PEG}$ for DRC as post-GR, and flags $\mathit{PEG}$ for congestion under rule R1, because GR utilization comes from the same global-routing run as the GR-overflow label. Under the L2-exact split, this same-stage input raises the design-level Spearman correlation from 0.843 to 0.957 and the congestion SSIM from 0.437 to 0.684. The design-level gain is about what duplicates give the placement-only model under the random split (0.952); the map-level gain is far larger (random-split SSIM 0.452), surpassed only by the memorizer's gain from duplicates. This gain does not transfer across families at design level (LOFO $\rho_s$ 0.368 against 0.393 for $P$), although the tile AUC does (0.938). The legitimate eGR inputs gain less (Spearman 0.859, SSIM 0.510) for a post-eGR claim. For DRC, neither eGR nor GR maps help our GBDT, plausibly because DRC hotspots at $32^2$ are dominated by family-specific regimes that later-stage congestion does not explain. A later-stage feature can thus buy a large gain or none, which is why L1 flags the claim regardless of effect size.

\subsection{RQ4: Do Pooled Scores Survive a Held-Out Family?}\label{sec:rq4}
Pooled design-level scores do not survive a held-out family. Under LOFO, the regime closest to deployment on a new design, the congestion scalar Spearman correlation falls from 0.843 (L2-exact) to 0.393, with $R^2=-1.518$, and the DRC scalar Spearman correlation from 0.456 to 0.023 ($R^2=-1.208$). Predicted magnitudes do not transfer across families, although tile-level AUC degrades less (Table~\ref{tab:regimes}). Table~\ref{tab:family} shows a second effect that pooling hides: even \emph{within} a family and under the L2-exact split, the design-level correlations are modest or negative for several families. For DRC, the pooled L2-exact Spearman correlation (0.456) exceeds every within-family value (0.084--0.329), so part of it comes from ranking families against each other rather than configurations within a design. For congestion, the pooled value (0.843) is close to that of zero-riscy (0.798), which supplies 90.5\% of the samples; the four small families, with $\rho_s$ from $-0.199$ to 0.683, contribute little to it. The zero-riscy LOFO fold is special: its predictor sees only the 362 samples of the four small families.

\subsection{RQ5: Do the Detectors Find Injected Leakage?}\label{sec:rq5}
\textbf{L1 content mode.} Content mode is a conservative screen that complements declared provenance. We disguised each of the 16 CircuitNet channels with five transformations (identity, random affine rescaling, Gaussian blur with $\sigma$=1, 10\% Gaussian noise, $\log(1{+}x)$) and added three channel sums, giving 83 disguised features whose stages L1 inferred from 300 samples. With the source channel in the library, the leak flag (stage $\succ$ placement) has precision 1.00 and recall 0.87, and the stage is exact in 0.93 of cases. With the source removed and only its siblings left, precision stays at 1.00 and recall falls to 0.43. In both settings no placement feature was flagged.

\begin{table*}[!t]
\caption{Per-family tile AUC and design-level Spearman correlation $\rho_s$ (placement-only inputs), L2-exact vs.\ LOFO. Within a family, $\rho_s$ is modest or negative for several families even without leakage.}\label{tab:family}
\centering\footnotesize
\begin{tabular}{@{}lcccccccccc@{}}
\toprule
 & \multicolumn{2}{c}{Vortex-small} & \multicolumn{2}{c}{nvdla-small} & \multicolumn{2}{c}{openc910-1} & \multicolumn{2}{c}{Vortex-large} & \multicolumn{2}{c}{zero-riscy}\\
\cmidrule(lr){2-3}\cmidrule(lr){4-5}\cmidrule(lr){6-7}\cmidrule(lr){8-9}\cmidrule(l){10-11}
Setting & AUC & $\rho_s$ & AUC & $\rho_s$ & AUC & $\rho_s$ & AUC & $\rho_s$ & AUC & $\rho_s$\\
\midrule
Cong., L2 exact & 0.872 & 0.178 & 0.841 & -0.079 & 0.874 & 0.683 & 0.833 & -0.199 & 0.874 & 0.798\\
Cong., LOFO & 0.864 & -0.111 & 0.846 & 0.143 & 0.712 & 0.107 & 0.845 & -0.062 & 0.822 & 0.302\\
DRC, L2 exact & 0.548 & 0.084 & 0.900 & 0.329 & 0.553 & 0.239 & 0.566 & 0.176 & 0.886 & 0.297\\
DRC, LOFO & 0.465 & -0.236 & 0.841 & 0.101 & 0.543 & -0.105 & 0.544 & 0.291 & 0.846 & -0.054\\
\bottomrule
\end{tabular}
\end{table*}

\begin{table}[!t]
\caption{Recall of injected near-duplicates. $D_4$ invariance recovers flipped and rotated copies; shifted and combined copies mostly escape. emb$s$: $s\times s$ embedding (package default: emb16\,+\,$D_4$, $\tau$=0.98); smooth: $5\times5$ pre-smoothing (not packaged).}\label{tab:inject}
\centering\footnotesize
\setlength{\tabcolsep}{1.5pt}
\begin{tabular}{@{}lcccccccc@{}}
\toprule
Method & id & $D_4$ & noise & scale & blur & shift & combo & all\\
\midrule
exact hash & 1.00 & 0.00 & 0.00 & 0.00 & 0.00 & 0.00 & 0.00 & 0.14\\
raw-pixel cosine, $\tau$=0.98 & 1.00 & 0.00 & 1.00 & 0.96 & 0.09 & 0.00 & 0.00 & 0.44\\
emb16 (no $D_4$), $\tau$=0.98 & 1.00 & 0.00 & 1.00 & 1.00 & 0.65 & 0.00 & 0.00 & 0.52\\
emb16 + $D_4$, $\tau$=0.98 & 1.00 & 1.00 & 1.00 & 1.00 & 0.65 & 0.00 & 0.00 & 0.66\\
emb8 + $D_4$ + smooth, $\tau$=0.97 & 1.00 & 1.00 & 1.00 & 1.00 & 1.00 & 0.30 & 0.26 & 0.79\\
emb8 + $D_4$ + smooth, $\tau$=0.98 & 1.00 & 1.00 & 1.00 & 1.00 & 1.00 & 0.16 & 0.07 & 0.75\\
\bottomrule
\end{tabular}
\end{table}

\textbf{L2 injected duplicates.} L2 misses most translated copies, and a perceptual threshold cannot delimit design families. We drew one representative per exact class (1,484) and injected 80 copies per augmentation (Table~\ref{tab:inject}). Exact hashing catches only identical copies and raw-pixel cosine fails under any spatial transform, whereas the package's $D_4$-invariant $16\times16$ embedding recovers flipped and rotated copies perfectly. A smoothed variant ($8\times8$, $D_4$, $5\times5$ pre-smoothing, $\tau$=0.97) adds tolerance to blur but recovers only 0.30 of the copies shifted by 1--2 pixels. Its precision is low (0.18) because of the data: at $\tau$=0.97, 84\% of the representatives already have a neighbor from a \emph{different} near-duplicate cluster (26\% at $\tau$=0.99). CircuitNet's configuration variants form a similarity continuum, so families must be made explicit, by name parsing or by design, and cannot be discovered from pixels.

\textbf{WL netlist fingerprints.} On the 12 netlists of the MiniFlow study (Section~\ref{sec:miniflow}) we created relabeled copies (1, 5 and 20\% of cells assigned a random function) and rewired copies (pin--net swaps). Plain WL-histogram cosine identifies the source of 91.7\% of the copies but barely separates distinct ISCAS'89 designs (maximum cross-design similarity 0.992). Log-weighted cosine over WL levels $\ge1$, our recommended option, separates the designs (maximum 0.365) and identifies 98.6\% of the copies (mean margin 0.110 at 20\% perturbation).

\section{Noise Floors and Stage Provenance on OpenROAD-flow-scripts}\label{sec:orfs}
We apply L3 and L1 to a production-grade open flow. L2's split audit is moot here because every evaluation is leave-one-design-out; the sweep itself, however, produced 17 cause runs bit-identical to their base (Section~\ref{sec:singlerun}), the ORFS counterpart of the \texttt{mp} coincidence in CircuitNet-N14.

\subsection{Runs}\label{sec:runs}
We ran ORFS \cite{orfs} at commit \texttt{eda8e55} with OpenROAD 26Q4-518-gbc739caf43 \cite{ajayi2019openroad} and Yosys 0.68+ on Ubuntu 24.04 under WSL2, with \texttt{NUM\_CORES=4} and four runs executing concurrently. The five designs, from the ORFS suite, are nangate45/\{aes, ibex, jpeg\} and sky130hd/\{aes, ibex\}. For each design, the \emph{base} run is the unmodified flow. A \emph{nuisance pool} of 16 runs scales only the clock period in the Synopsys Design Constraints (SDC) file, and with it the I/O delays (20\% of the period), by a factor drawn from $\mathcal{U}(0.995,1.005)$, so that with the base each design has 17 draws. \emph{Cause} runs each change one knob. The synthesis knobs are \texttt{ABC\_AREA} (toggled from its base value) and \texttt{SYNTH\_HIERARCHICAL}, and the floorplan knob is \texttt{CORE\_UTILIZATION}$\pm$3, which nangate45/aes lacks because it sets its die area directly. The placement knobs are \texttt{PLACE\_DENSITY\_LB\_ADDON}$\pm$0.05, \texttt{GPL\_TIMING\_\allowbreak DRIVEN=0} and \texttt{GPL\_ROUTABILITY\_DRIVEN=0}. The CTS knob, \texttt{CTS\_CLUSTER\_SIZE}$\times$0.5/$\times$2, is changed on sky130hd only, and the global-routing knobs are \texttt{ROUTING\_\allowbreak LAYER\_ADJUSTMENT}$\pm$0.1, which never took effect (Section~\ref{sec:singlerun}), and \texttt{TNS\_END\_PERCENT=50}. A \emph{duplicate} run sets \texttt{TNS\_END\_PERCENT} to its base value, 100. Seven further designs have a base and a clock-jitter pool but no knob changes: asap7/\{aes, gcd, ibex\}, nangate45/\{dynamic\_node, gcd\} and sky130hd/\{gcd, riscv32i\}. Six designs, nangate45/\{aes, ibex, jpeg\}, sky130hd/\{aes, ibex\} and asap7/ibex, also have eight density-jitter runs each (Section~\ref{sec:floors}). All used this build; the kept logs of asap7/\{aes, gcd\} and nangate45/dynamic\_node omit the Yosys version.

All but one of the 147 planned runs of the five designs completed. The exception, sky130hd/ibex with \texttt{GPL\_ROUTABILITY\_\allowbreak DRIVEN=0}, was stopped after more than 40\,h as detailed routing did not converge; we treat it as a time-out. Merged with step-qualified keys, ORFS's per-step metrics files give 574 QoR and 29 runtime keys over 16 steps.

\subsection{Identical Inputs Reproduce Identical Results}\label{sec:identical}
In all five designs, the duplicate run is bit-identical to the base in all 574 QoR keys; only runtime keys differ. Six further repeats of nangate45/aes, two each at 4, 8 and 16 threads, agree in all 447 QoR keys its metric files report, as do the ten base repeats of Section~\ref{sec:singlerun} in all 574. The nuisance pool thus measures \emph{inherent tool noise} \cite{kahng2002noise}, not run-to-run randomness.

The jitter is not QoR-neutral: dynamic power scales with clock frequency, and timing-driven steps react to the period. Pool power is correlated with the clock factor (down to $r=-0.92$), although a proportional dependence would explain a CV of only 0.29\%. We therefore report each floor raw and \emph{detrended}, i.e., after removing a linear effect of the clock factor; its prediction interval uses the residual SD ($n_{\mathrm p}-2=15$ degrees of freedom) and the leverage term. The detrended floor is smaller, so its counts are the conservative ones.

\begin{table}[!t]
\caption{ORFS nuisance floors: pool CV\% over 17 draws (base and 16 clock-jitter runs); the single-run MDI is 3.00\,CV. rWL, GRT: routed, global-route wirelength. WNS/TNS CVs are relative to means near zero (e.g.\ WNS $-0.019$\,ns, SD 7\,ps on nangate45/aes): read them as absolute spreads. gcd: 266--513 cells, 3--13 distinct rWL values. dyn.\_node: only the two literal clock periods are scaled, not the I/O delays.}\label{tab:floors}
\centering\footnotesize
\setlength{\tabcolsep}{2.2pt}
\begin{tabular}{@{}llcccccccc@{}}
\toprule
 & Design & rWL & GRT & vias & DRV & area & power & WNS & TNS\\
\midrule
\multirow{5}{*}{\rotatebox{90}{nangate45}} & aes & 0.20 & 0.27 & 0.28 & 2.25 & 0.31 & 0.49 & 38 & 51\\
 & ibex & 0.56 & 0.36 & 0.25 & 3.39 & 0.19 & 0.31 & 27 & 54\\
 & jpeg & 0.83 & 0.77 & 0.42 & 1.97 & 0.20 & 0.62 & 7.91 & 8.86\\
 & dyn.\_node & 0.35 & 0.38 & 0.17 & 4.09 & 0.98 & 1.22 & 1.21 & 1.42\\
 & gcd & 4.78 & 3.73 & 2.18 & 33 & 2.17 & 3.42 & 1.59 & 0.81\\[2pt]
\multirow{4}{*}{\rotatebox{90}{sky130hd}} & aes & 1.09 & 0.97 & 0.67 & 65 & 1.31 & 1.31 & 17 & 19\\
 & ibex & 1.15 & 1.15 & 0.80 & 66 & 1.10 & 1.43 & 11 & 19\\
 & riscv32i & 2.35 & 1.99 & 0.74 & 73 & 0.98 & 1.44 & 14 & 36\\
 & gcd & 1.16 & 1.30 & 0.57 & 4.79 & 0.56 & 1.72 & 2.12 & 1.23\\[2pt]
\multirow{3}{*}{\rotatebox{90}{asap7}} & aes & 0.51 & 0.59 & 0.91 & 2.75 & 0.69 & 0.76 & 49 & 67\\
 & ibex & 0.37 & 0.30 & 0.42 & 4.29 & 0.31 & 0.70 & 25 & 43\\
 & gcd & 1.54 & 1.52 & 2.38 & 20 & 1.08 & 2.45 & 4.24 & 9.38\\
\bottomrule
\end{tabular}
\end{table}

\begin{table}[!t]
\caption{Single-run changes of 1--3\% from real knob changes that fall below the ORFS nuisance floor ($\alpha$=0.05; 8 metrics; inert and no-op runs excluded). Dist.: distinguishable from nuisance. Below floor: inside the $t$ prediction interval (PI) of the 17-draw pool, the PI of the detrended pool (detr.), or the pool's range. Improvements: those that improve the metric (PI).}\label{tab:small}
\centering\footnotesize
\setlength{\tabcolsep}{1.6pt}
\begin{tabular}{@{}lcccccccc@{}}
\toprule
 & & & \multicolumn{4}{c}{$|\Delta|\in[1,3]\%$} & \multicolumn{2}{c}{improvements}\\
\cmidrule(lr){4-7}\cmidrule(l){8-9}
 & & & & \multicolumn{3}{c}{below floor} & & below\\
\cmidrule(lr){5-7}
Platform & pairs & dist. & $n$ & PI & detr. & range & $n$ & floor\\
\midrule
nangate45 (3 designs) & 168 & 77 & 31 & 9 & 9 & 8 & 9 & 2\\
sky130hd (2 designs) & 136 & 49 & 38 & 30 & 24 & 25 & 8 & 5\\
All (5 designs) & 304 & 126 & 69 & 39 & 33 & 33 & 17 & 7\\
\bottomrule
\end{tabular}
\end{table}

\subsection{Measured Noise Floors}\label{sec:floors}
On sky130hd for routed wirelength and power, and on all platforms for timing and violation counts, a single run cannot resolve differences of 1--3\%. For the pool CVs of Table~\ref{tab:floors}, a single-run A/B comparison has the MDI $t_{0.975,16}\sqrt2\,\mathrm{CV}=3.00\,\mathrm{CV}$. Routed wirelength (rWL) varies by 1.09--2.35\% and power by 1.31--1.72\% on all four sky130hd designs, against 0.20--0.83\% rWL on nangate45 and 0.37--0.51\% on asap7 apart from gcd. The gcd designs are noisier on every platform (up to 4.78\% rWL), so the floor depends on the design, not only the platform. The violation count after the first detailed-routing iteration (DRV) and the worst and total negative slack (WNS, TNS) are noisier still (MDI ${\ge}3.6\%$, except 2.4\% for TNS on nangate45/gcd). On sky130hd the MDI is 3.3--7.0\% for rWL and 3.9--5.2\% for power. A true difference equal to the MDI is detected half of the time; detection with 80\% power needs about $(t_{0.975,16}+t_{0.80,16})\sqrt2\,\mathrm{CV}\approx4.2\,\mathrm{CV}$, e.g.\ 4.9\% rWL and 6.0\% power on sky130hd/ibex. Five nuisance draws per configuration lower its MDIs (3.4\% rWL, 4.3\% power) to $t_{0.975,16}\sqrt{2/5}\,\mathrm{CV}$, i.e.\ 1.5\% and 1.9\%. The pool test of Section~\ref{sec:singlerun} resolves changes above $t_{0.975,16}\sqrt{1+1/17}\,\mathrm{CV}\approx2.18\,\mathrm{CV}$ from the pool mean.

The base run is one draw and can be atypical: on sky130hd/ibex it has the lowest rWL and power of all 17 draws (the pool mean lies 2.8\% and 2.2\% above it), so a change measured against it partly reflects regression to the mean. Fig.~\ref{fig:orfs} and the test below therefore use the pool.

\textbf{A second nuisance family.} The density runs keep the clock and shift only \texttt{PLACE\_DENSITY\_\allowbreak LB\_ADDON}, up or down by 0.5--1.5\% of its base value (0.2; 0.25 on sky130hd/ibex). One sky130hd/aes run failed the final power-grid connectivity check (PSM-0069, deterministically) and is excluded; keeping it for the routing metrics changes no conclusion. Four of the other 47 runs repeated the four-decimal value of another run of their design and its results bit-identically; kept as draws, they move the medians below by at most 0.07 and no count. With the base (8--9 draws), their CVs are 0.32--1.6 times the raw and 0.69--1.8 times the detrended clock-jitter CVs on nangate45 and asap7/ibex (medians 0.87 and 0.92 over 32 design--metric pairs), and 0.63--1.4 and 0.71--1.8 times on sky130hd (medians 1.29 and 1.37 over 16 pairs; rWL CV 0.92\% and 1.65\%, power 1.23\% and 1.97\% on aes and ibex). Unlike the clock factor, the density offset shows no detectable linear effect on any sky130hd metric but DRV ($|r|\le0.31$; 8--9 draws need $|r|\ge0.67$ for 5\% significance; DRV on aes: $r=0.71$). As a CV from 8--9 draws has a relative standard error of about 25\% for normal data (about 30\% for its ratio to a 17-draw CV), the floors of all six designs are of the same order under both families: on sky130hd/aes and ibex the floor is not specific to clock jitter (riscv32i and gcd were not density-jittered).

\subsection{Single-Run Changes Against the Floor}\label{sec:singlerun}
On sky130hd, most single-run changes of 1--3\% cannot be told apart from nuisance; on nangate45, fewer than a third. We call a change of 1--3\% a change \emph{of reported size}; this is our working assumption about typical QoR claims, not a survey result. We treat every cause run as a claimed change of each metric relative to the base and test its value $v$ against the pool with a two-sided $t$ prediction interval, $t=(v-\bar x)/(s\sqrt{1+1/n_{\mathrm p}})$ with $n_{\mathrm p}-1=16$ degrees of freedom, where $\bar x$ and $s$ are the mean and standard deviation of the $n_{\mathrm p}=17$ pool values ($\alpha=0.05$).

\textbf{No-ops and inert knobs.} Of the 56 cause runs, 18 leave all eight headline metrics unchanged, and only the tool logs tell why. Ten are \emph{configuration no-ops}: on nangate45 and sky130hd the script that \texttt{FASTROUTE\_TCL} names hard-codes the layer adjustment; the logs show that script sourced, the routing resources of the base and no trace of our \texttt{ROUTING\_\allowbreak LAYER\_\allowbreak ADJUSTMENT}$\pm$0.1, so these runs repeat the base. Eight are \emph{inert knobs}: \texttt{ABC\_AREA} on 3 designs, \texttt{TNS\_END\_\allowbreak PERCENT=50} on 3 (with the base's repair counts) and \texttt{CTS\_\allowbreak CLUSTER\_SIZE}$\times$2 on sky130hd/aes (where the cluster-diameter limit binds), all of which the logs show reached the tool; and \texttt{GPL\_ROUTABILITY\_DRIVEN=0} on nangate45/aes, which lacks only four routability diagnostics of the base, as the base never triggered routability-driven inflation. Apart from this run, all 18 are bit-identical to the base in every QoR key. Comparing settings would count all 18 as effective changes; comparing results alone cannot tell a knob that did nothing from one that never arrived.

\begin{figure*}[!t]
\centering
\includegraphics[width=\textwidth]{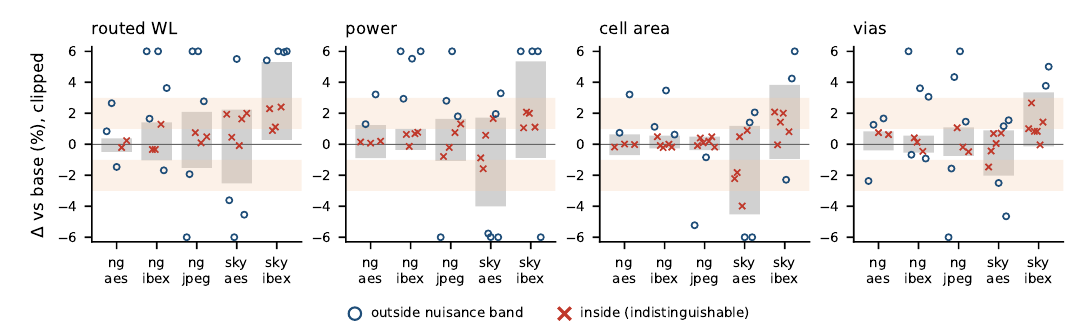}
\caption{On sky130hd, single-run changes of 1--3\% mostly fall inside the nuisance band. Markers: effective cause runs relative to the base (ng: nangate45, sky: sky130hd); crosses: not distinguishable from nuisance. Grey: 95\% prediction band of the 17 clock-jitter draws, centered on their mean; shaded rows: 1--3\%. Values beyond $\pm6\%$ clipped; four of eight metrics shown.}
\label{fig:orfs}
\end{figure*}

\textbf{Small changes.} Table~\ref{tab:small} and Fig.~\ref{fig:orfs} cover the remaining 304 cause--metric pairs, the 38 effective runs times eight metrics, all with a nonzero change. Of the 69 changes of 1--3\%, 39 (57\%) are \emph{below the floor}: 30 of 38 (79\%) on sky130hd, against 9 of 31 (29\%) on nangate45. On sky130hd this holds, against clock jitter, for 6/6 rWL, 6/7 power and 5/8 area changes in the range, and the largest rWL change below the floor is 2.4\%. Of the 17 \emph{improvements}, the direction a paper reports, 7 are below the floor (5 of 8 on sky130hd). The overall count depends on the test, the sky130hd majority does not: the detrended floor and the range check leave 24 and 25 of 38 below the floor. Measuring the change from the pool mean instead of the base leaves 45 of 75 changes of 1--3\% below the floor (29 of 38 on sky130hd), and the sky130hd majority holds for both designs either way (aes 14 of 21, ibex 16 of 17 from the base). Nor does it depend on the nuisance family: against the sky130hd density pools (7--8 degrees of freedom, intervals 11--15\% wider at equal SD), 28 of the 38 changes are below the floor, 23 below both floors. The verdict thus depends on the family for 12 changes: density pools resolve wirelength changes more often (below the floor: rWL 3 of 6, GRT 3 of 8; on sky130hd/aes no rWL change of three, as its density pool's mean rWL lies 0.9\% below the clock pool's) and area, power and via changes less often (7 of 8, 7 of 7, 6 of 7). Of 24 further same-build clock draws per design (two continue the pool's random stream), the 22 independent ones check the interval out of sample: 34 of their 880 metric values (3.9\%, nominal 5\%) fall outside the 17-draw intervals. Against all 41 draws, the wirelength, via, area and power CVs change by factors of 0.90--1.23, and 35 of the 69 changes (29 of 38 on sky130hd) stay below the floor.

\begin{table*}[!t]
\caption{L1 verdicts on ORFS feature sets. A placement-stage claim passes only with floorplan and placement keys (FS1). Label: detailed-route wirelength from step 5\_2\_route (stage DR); FS5: sign-off WNS. Constant keys are dropped.}\label{tab:orfsl1}
\centering\footnotesize
\begin{tabular}{@{}llclcccl@{}}
\toprule
Set & Features & $|F|$ & claim & leak & warn & supported $c^\star$ & verdict\\
\midrule
FS1 & 2\_*, 3\_* (all floorplan+placement keys) & 194 & placement & 0 & 0 & placement & PASS\\
FS2 & FS1 + 4\_1\_cts keys & 239 & placement & 45 & 0 & CTS & FAIL\\
FS2' & FS2, claim declared post-CTS & 239 & CTS & 0 & 0 & CTS & PASS\\
FS3 & FS1 + 5\_1\_grt wirelength & 195 & placement & 1 & 0 & GR & FAIL\\
FS4 & FS1 + 5\_2\_route DRV count & 195 & placement & 1 & 0 & none & FAIL\\
FS5 & 4\_1\_cts timing $\to$ signoff WNS & 12 & CTS & 0 & 0 & CTS & PASS\\
FS6 & 6\_report keys, step and tag stripped & 20 & placement & 0 & 19 & undetermined & WARN\\
\bottomrule
\end{tabular}
\end{table*}

\begin{figure}[!t]
\centering
\includegraphics[width=\columnwidth]{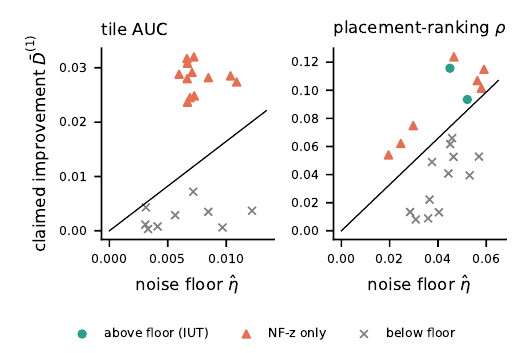}
\caption{Most claimed improvements that exceed the noise floor still fail the design-level test. $\Dbar$ against $\hat\eta$ for the 21 predictor pairs per metric (MiniFlow, $n$=11 designs, 6 re-routes per placement); line: $\Dbar=1.645\hat\eta$ (NF-$z$ at $\alpha$=0.05). Circles: above the floor by the IUT; triangles: pass NF-$z$ only; crosses: below the floor.}
\label{fig:miniflow}
\end{figure}

\begin{table}[!t]
\caption{Pairwise ``improvements'' among the seven MiniFlow hotspot predictors that each test declares significant (21 pairs per metric, $\alpha$=0.05). Layout: Wilcoxon over layouts (one realization). NF-$z$: Prop.~4(b). Design: both design-level tests on replicate-averaged differences. MDI $=1.645\times$ median $\hat\eta$; detection with 80\% power needs $2.49\hat\eta$, i.e.\ 0.017 AUC.}\label{tab:miniflow}
\centering\footnotesize
\setlength{\tabcolsep}{2.6pt}
\begin{tabular}{@{}lccccccc@{}}
\toprule
Metric & pairs & layout & NF-$z$ & design & IUT & median $\hat\eta$ & MDI\\
\midrule
tile AUC & 21 & 9 & 12 & 0 & 0 & 0.0069 & 0.0114\\
placement-ranking $\rho_s$ & 21 & n/a & 9 & 3 & 2 & 0.0450 & 0.0740\\
\bottomrule
\end{tabular}
\end{table}

\subsection{Multi-Design Claims}\label{sec:multidesign}
No knob improvement spanning the designs passes the IUT, although the design-level test has little power with $n\le5$. For gains claimed \emph{across} designs, the IUT's \nfz{} uses $\hat\eta=\sqrt{\sum_i2\,\mathrm{CV}_i^2}/n$ for one run per configuration, and its design-level test is a one-sided exact Wilcoxon test (a bootstrap has too few distinct resamples at $n\le5$). Of the $7\times8=56$ combinations of the eight metrics with the seven knob settings that change QoR on at least three designs (hierarchical synthesis, utilization $\pm3$, density $\pm0.05$, timing- or routability-driven placement off), 8 show a positive mean improvement, 6 of these pass \nfz, and 0 pass the IUT. Disabling routability-driven placement reduces rWL by 2.46\% on average over the 3 designs where it completes and has an effect, but the mean is carried by one design: sky130hd/aes improves by 7.8\%, whereas the rWL of nangate45/ibex ($-0.3\%$) and nangate45/jpeg ($+0.7\%$) changes by less than one pool CV. \nfz{} gives $p=2.1\times10^{-4}$ and, with $\hat\eta=0.70\%$, $p_{\mathrm{rep}}=0.99$ (Proposition~\ref{prop:nf}(d)); being conditional on the three designs, neither registers that one design carries the gain. With $n=3$ the Wilcoxon test cannot reject ($p=0.375$; its smallest attainable value is $2^{-3}=0.125$). Disabling timing-driven placement reduces cell area by an average of 1.56\% over 5 designs, again mostly through sky130hd/aes ($-8.0\%$; nangate45/ibex worsens by 3.5\%; $p_{\mathrm{nf}}=0.0008$, Wilcoxon $p=0.219$), while rWL \emph{worsens} on all five designs (by 0.8--68\%; mean 18.5\%, median 8.2\%). \nfz{} alone thus passes gains that the design-level test does not support; a claimed 2\% wirelength reduction needs perturbed runs per configuration and enough designs for that test to reject.

\subsection{Stage Provenance of ORFS Metrics}\label{sec:orfsl1}
On ORFS, provenance must be keyed by flow step, because metric names alone are ambiguous and other flows' name rules fail. The registry maps a key by its step prefix: \texttt{1\_*}, \texttt{2\_*}, \texttt{3\_*} and \texttt{4\_*} to \stg{netlist}, \stg{floorplan}, \stg{placement} and \stg{cts}; \texttt{5\_1\_*} to GR; \texttt{5\_2\_*} and \texttt{5\_3\_*} to DR; and \texttt{6\_*} to \stg{signoff}. The 574 QoR keys split into 20 netlist, 57 floorplan, 188 placement, 57 CTS, 76 GR, 92 DR and 84 sign-off.

Three properties make a name-only ontology unsafe. First, 81 of the 221 metric names are reported by more than one step, 50 of them with values that differ between steps in some run (e.g.\ sign-off cell area exceeds floorplan cell area by a median of 20.6\%). Second, 85 late-step keys carry forward, in every run, a value that an earlier step reports; for them the prefix rule may assign a later stage than necessary, never an earlier one. Third, the name patterns of Section~\ref{sec:tool} fail on ORFS names. Applied to names without the step prefix, they leave 164 unresolved and assign 18 to a stage earlier than their step; 9 of these would hide an R2 violation of a placement-stage claim, e.g.\ \texttt{cts\_\_dpl\_\_hpwl\_\_delta} read as \stg{placement}. With patterns for ORFS step tags (\texttt{cts\_\_}, \texttt{globalroute\_\_}, \dots), 35 keys remain unresolved, 1 is early, and 0 hide a violation.

Table~\ref{tab:orfsl1} checks ``pre-route'' rWL predictors. Floorplan and placement keys alone (FS1, 194 keys) pass. Adding the CTS keys (FS2) or the global-route wirelength (FS3) violates R2 for a placement-stage claim (FS2 passes once the claim is post-CTS, FS2'), and the first-iteration DRV count (FS4), from the label's own step, violates R1. Sign-off names stripped of step and tag (FS6) raise \textsc{warn}s and are not certified.

\textbf{What the leak buys.} We fit a linear predictor of the change of final rWL relative to the design's base run, on the 141 non-base runs with leave-one-design-out evaluation. With the two FS1-admissible placement wirelength estimates (the estimated-wirelength keys of steps 3\_3 and 3\_5), each relative to the design's base, it reaches $R^2=0.595$ (mean absolute error 1.51\%, Spearman correlation 0.723). Adding one leaked key, the global-route wirelength of step \texttt{5\_1\_grt}, raises this to $R^2=0.947$ (0.66\%, 0.822). $R^2$ is dominated by the few large changes (e.g.\ timing-driven placement off), and the rank correlation gains less. The ``pre-route'' model with GR wirelength is thus accurate to roughly the nuisance floor of sky130hd rWL, but answers a post-GR question.

\section{Learned Predictors Under an Emulated Noise Floor}\label{sec:miniflow}
Comparing \emph{learned predictors} against a noise floor requires per-tile labels for many placements, each generated repeatedly, which is affordable only where the router can be re-run in isolation. MiniFlow provides this by emulation: its router is seeded and models thread-dependent batching, so a new seed or thread count is a nuisance perturbation (Section~\ref{sec:noise}).

\textbf{Setup.} MiniFlow is a pure-Python, checkpointable six-stage placement and routing flow (floorplanning, ePlace-style global placement, Tetris legalization, swap-based detailed placement, negotiated-congestion global routing with A$^*$ rip-up-and-reroute, and Elmore static timing analysis). We run it on twelve public ISCAS'85/'89 and EPFL netlists (1.3k--43k cells). From 20 seeded runs per design (10 for the two largest designs) we take the detailed-placement checkpoints and re-run only global routing six times per placement, with new seeds and thread counts $\in\{4,8,16\}$. This yields 1,200 label replicates on 200 fixed placements of 11 designs (epfl\_voter routes with zero overflow and is excluded).

Seven hotspot predictors per global-routing cell (GCell) are trained leave-one-design-out on the first replicate of the other designs, on features drawn from six placement-stage maps (RUDY, long-net RUDY, pin count, cell area, IO pin count, distance to the edge) and their $3\times3$ means. M0 scores tiles by raw RUDY. M1, M2 and M3 are logistic regressions on RUDY and pin count, on all six maps, and on the six maps and their $3\times3$ means. M4 is a GBDT (100 rounds, 15 leaves) and M5 a larger one (200 rounds, 31 leaves). M6 differs from M4 only in random seed and subsample.

All 21 pairs of predictors are compared on the per-design mean tile AUC and on ``placement ranking'', the within-design Spearman correlation between the predicted hotspot mass and the realized hotspot count across the design's placements. Each pair is oriented so that $B$ has the higher single-realization mean, as a paper would report it. Because the orientation is chosen after seeing $\Dbar$, \nfz{} is then a two-sided test at level $2\alpha$, and the other tests, the layout-level reference included, inherit the same selection; the pass counts below are therefore upper bounds on those of a two-sided level-$\alpha$ analysis. The units are the $n$=11 designs; the layout-level reference test treats every placement as an independent sample.

\textbf{Routed hotspot labels are noisy.} Re-routing an \emph{identical} placement with a new seed or thread count changes MiniFlow's hotspot set substantially: the mean Jaccard overlap of the hotspot GCells of two re-routes ranges from 0.04 (s38417) to 0.82 (epfl\_sin), lowest for sparse-overflow designs.

\textbf{Layout-level significance does not survive.} The layout-level test declares 9 of the 21 AUC differences significant, and none of them passes the IUT (Table~\ref{tab:miniflow}, Fig.~\ref{fig:miniflow}). All 9 fail the design-level test, and 1 also lies within the rerun noise floor. With 11 designs that test has limited power, so the outcome shows not that the improvements are absent but that the data cannot support them, and that the layout-level test owes its significance to an overstated sample size (Section~\ref{sec:noise}).

\textbf{The floor sets a resolution limit.} The median AUC floor is $\hat\eta=0.0069$, so differences below about 0.011 AUC cannot be told from a rerun. For placement ranking, $\hat\eta=0.0450$ and the MDI is 0.074; only 2 of 21 ranking ``improvements'' pass the IUT, both for M5 against logistic models.

\textbf{NF-$z$ alone is not sufficient.} M6 differs from M4 only in seed and subsample, yet it ``improves'' placement ranking by $\Dbar=0.062$ with $p_{\mathrm{nf}}=0.006$, while the design-level test gives $p=0.52$. \nfz{} conditions on the trained models and cannot see training-seed variance. Within the IUT, the design-level test withholds support from this spurious gain, as from the knob gains that passed \nfz{} (Section~\ref{sec:multidesign}). The IUT should thus be reported with several training seeds. In these data the design-level test is the binding part of the IUT: only one of the 42 comparisons of Table~\ref{tab:miniflow} passes it but fails \nfz, and on ORFS it never rejects.

\section{Reporting Checklist and Recommendations}\label{sec:checklist}
Table~\ref{tab:checklist} condenses the audit into twelve items, each with the \LA{} auditor that checks it (items 7 and 9 have no automated check; for item 8, L3 takes the unit as declared). It supplies the EDA-specific part of the machine-checkable evaluation contract that the ML EDA Commons \cite{chhabria2025commons} and, in general ML, model-info sheets and REFORMS \cite{kapoor2023leakage,kapoor2024reforms} call for. Each item answers a failure observed above. Items 1--3: later-stage features lifted the congestion and ``pre-route'' ORFS predictors but not DRC (Sections~\ref{sec:rq3}, \ref{sec:orfsl1}), so effect size is no criterion. Items 4--7 and 9: the twin pairing left 35.2\% exposure, and pooled scores hid a held-out-family collapse and weak within-family correlations (Sections~\ref{sec:rq1}, \ref{sec:rq4}). Items 8 and 10: a layout-level test certified 9 of 21 differences that no design-level test supported (Section~\ref{sec:miniflow}). Item 11: identical reruns measured no noise, whereas a perturbation pool put 39 of 69 changes of reported size below the floor; its checks answer the ten \texttt{ROUTING\_\allowbreak LAYER\_ADJUSTMENT} no-ops, a first nangate45/dynamic\_node pool whose SDC has no clock-period variable (no override applied, 17 identical draws, $\hat\eta=0$; Table~\ref{tab:floors} uses its rerun) and the density draw that failed the flow. Item 12: \nfz{} alone passed unsupported gains.

\begin{table}[!t]
\caption{Reporting checklist for ML-for-EDA evaluations. ``Check'': the auditor that applies.}\label{tab:checklist}
\centering\footnotesize
\setlength{\tabcolsep}{3pt}
\begin{tabular}{@{}rp{6.2cm}l@{}}
\toprule
\# & Item & Check\\
\midrule
\multicolumn{3}{@{}l}{\emph{Stage provenance}}\\
1 & Claimed prediction stage $c$ and label stage $\sigma(y)$ stated & L1\\
2 & Every input feature mapped to the flow stage/tool run that produced it; supported claim $c^\star(F)$ reported & L1 (R1--R5)\\
3 & Features at stages $\succ$ \stg{placement} (CTS, eGR, GR) reported as a separate model variant, not mixed into a ``placement-stage'' comparison & L1\\
\multicolumn{3}{@{}l}{\emph{Split hygiene}}\\
4 & Unit of splitting named (sample / twin / floorplan / design family) and justified & L2\\
5 & Exact-input duplicate classes and near-duplicate clusters reported (count, largest size) & L2\\
6 & Exposure $E_\tau$ of the evaluation split reported; target $E_1=0$; a 1-NN lookup baseline reported under the same split & L2, Prop.~1\\
7 & Leave-one-design(-family)-out results reported next to in-distribution results & ---\\
\multicolumn{3}{@{}l}{\emph{Statistics and noise}}\\
8 & Statistical unit = design (or cluster), not tile/layout; $n$ stated & L3\\
9 & Per-design results (table or figure), not only pooled means & ---\\
10 & CIs by cluster bootstrap; paired one-sided tests (Wilcoxon / bootstrap) for claimed gains & L3\\
11 & Label noise floor $\hat\eta$ from \emph{nuisance-perturbed} reruns (identical reruns of a deterministic tool give none) or an explicit statement that it is unknown; the tool log must show that every perturbation and knob override reached the tool, and the pool must show nonzero dispersion and report failed draws; the perturbation family is named, as single-run verdicts can depend on it & L3\\
12 & Gains labeled ``above floor'' only if the intersection--union test of Prop.~4 rejects; $p_{\mathrm{rep}}$ reported & L3\\
\bottomrule
\end{tabular}
\end{table}

\textbf{Recommendations.} For OpenROAD evaluations, do not estimate noise from identical reruns, which were bit-identical in our runs; draw a nuisance pool for the baseline \emph{and} each compared configuration (we used 16 clock-jitter draws per design) and compare against the pool, not one possibly extreme base run. Treat single-run QoR changes below the MDI of Table~\ref{tab:floors} as unresolved, e.g.\ 3.3--7.0\% rWL and 3.9--5.2\% power on sky130hd. For CircuitNet-N14, group by exact-input hash, not by sample or twin pair alone. Treat zero-riscy (3,456 knob variants of one RTL design) as one family and report per-family results, above all for DRC: median hotspot counts range from 5 tiles (openc910-1) to 3,300 (nvdla-small).

\section{Threats to Validity and Limitations}\label{sec:threats}
\textbf{External validity.} The CircuitNet study covers five of the eight N14 designs and 3,818 of the documented 10,345 samples (the 6,527 of RISCY, RISCY-FPU and nvdla-large, absent from the archives we used, are unaudited), 90.5\% of them zero-riscy, so pooled metrics mostly describe one RTL family; hence the per-family numbers. The twins and the \texttt{mp} coincidence describe the public release we downloaded, not the intent of the generating flow. The OpenROAD floors cover 12 designs on three platforms, but the knob study only five designs on two; all are from the ORFS suite, with $\pm0.5\%$ clock jitter (on nangate45/dynamic\_node without I/O-delay scaling), 17 draws per design and \texttt{NUM\_CORES=4}, and placement-density jitter on six designs with 8--9 draws. ORFS has no setting that renames or reorders instances, and we varied none of its random-seed variables (e.g.\ \texttt{GRT\_SEED}), so these families are unmeasured. Identical results for identical inputs are shown at one commit, for same-thread duplicates of the five designs and across 4, 8 and 16 threads for one design. Lacking an ORFS hotspot-map dataset, the comparison of learned predictors rests on MiniFlow, whose seed and thread replicates \emph{emulate} tool noise. Its simplifications are material (12 netlists of 1.3k--43k cells, pins at cell centers, no CTS, 2-D uniform-capacity global routing without layer assignment or detailed routing, a linear delay model, an uncharacterized NanGate45-inspired library), and its routed-wirelength seed CV (0.4--4.8\%) is of the order of the ORFS nuisance CV (0.20--4.78\%), so MiniFlow floors show the \emph{mechanism}, not a calibrated magnitude. No commercial-flow floor is measured, and no $\hat\eta$ is transferred to CircuitNet's labels.

\textbf{Internal validity.} The CircuitNet study relies mainly on tile-level GBDTs and a 1-NN memorizer. The compact CNN (two splits, $32^2$, 8 epochs, far below published training budgets) gave no usable DRC evidence, and larger CNNs may memorize duplicates better, which is unmeasured. Except for the GBDT's random and L2-exact splits (five seeds, Section~\ref{sec:rq2}), regimes have one seed, with uncertainty from cluster bootstraps. The ORFS audit excludes the time-out run and the failed density run from all statistics (the latter's routing metrics enter only a sensitivity check). L1's guarantee is relative to its ontology; its content mode confuses the correlated eGR and GR maps and misses most leaked features whose source channel is absent from the library (recall 0.43). The perceptual embeddings cannot separate CircuitNet's configuration variants at $\tau\le0.98$ and tolerate one- or two-pixel translations poorly, and WL fingerprints were validated only on synthetic perturbations of 12 netlists.

\textbf{Construct validity.} Models are trained at $32^2$ and fingerprints computed at $64^2$, coarser than CircuitNet's $256^2$, so absolute SSIM and AUC values are not comparable with published ones; only the \emph{differences between regimes} are studied. The decoding of \texttt{fi} and the alignment of the eGR and GR grids are inferred, not documented. On ORFS, clock jitter is not QoR-neutral for power and timing; the detrended floors bound this effect without removing it, and the density pools, which keep the clock, give floors of the same order. On MiniFlow, the replicates cycle through router thread counts, so they are not exactly exchangeable, and $\hat\eta$ includes thread-count effects by design. The 1--3\% changes are 8 dependent metrics of the same runs, so Table~\ref{tab:small} counts how often such a claim would be unresolved, not a family-wise error rate.

\textbf{Statistical conclusion validity.} Proposition~\ref{prop:nf} is asymptotic in the number of designs and proved in sketch. The MiniFlow study has $n\le11$, where the normal approximation is only indicative, and the ORFS study $n\le5$, where the Wilcoxon test reaches at best $p=2^{-n}$ and cannot reject for $n\le4$. Part (c) presumes a level-$\alpha$ design-level test; the Wilcoxon test has this level only under symmetric unit differences and the bootstrap only asymptotically, so we read $p$-values near $\alpha$ cautiously. Model \eqref{eq:model} assumes a common replicate mean and variance per design and ignores correlation between designs routed with the same software version. The ORFS prediction intervals assume near-normal pool values, a poor assumption for DRV counts (hence the range check), and, like \nfz{} in Section~\ref{sec:multidesign}, that a knob change leaves the nuisance noise unchanged, as the floor is measured on the base configuration.

\section{Conclusion}
A reported ML-for-EDA gain rests on three properties absent from the results table: stage provenance, split exposure and the tool's noise floor. Each can be checked mechanically, and each changed a conclusion in our data. A CircuitNet-N14 subset holds 1,484 distinct inputs among 3,818 samples, and its twin pairing leaves more than a third of samples exposed, as Proposition~\ref{prop:exposure} predicts; inflation was largest for a memorizer and for design-level metrics. The trained congestion predictor drew its largest gain from same-stage GR inputs, and on ORFS one global-route key raised the $R^2$ of a ``pre-route'' wirelength predictor from 0.595 to 0.947. In our OpenROAD runs identical inputs gave identical results, but against a $\pm0.5\%$ clock jitter 39 of 69 single-run changes of 1--3\% were indistinguishable at the 5\% level, 30 of them on sky130hd, where a placement-density jitter on two designs gave floors of the same order. On an emulated flow, no layout-level-significant AUC gain passed the IUT.

The supported claim, the exposure and the noise floor thus belong next to the accuracy table, as the checklist of Section~\ref{sec:checklist} requires. The decisive next experiment is an ORFS hotspot-map dataset with learned predictors and several nuisance families, replacing the emulated floor by a measured one. A commercial-flow floor, full-resolution CNN baselines and a community trial of the checklist would follow.

\section*{Artifact}
The artifact comprises the \LA{} package (\texttt{python -m leakaudit} with subcommand \texttt{provenance}, \texttt{dupes} or \texttt{noisefloor}) and scripts that turn saved intermediate results (fingerprint and cluster caches, result tables, out-of-fold predictions, re-route outputs and the merged ORFS metric table) into the number macros, table bodies and figures of this paper, without rerunning a flow or retraining a model. The OpenROAD records (each run's command line, knobs and per-step metrics) are read from the directory named by \texttt{ORFS\_DATA}. Without the manuscript's sources, the scripts reproduce the macro files and table bodies byte for byte, and the figures pixel for pixel for an unchanged plotting library.

\section*{Acknowledgment}
Generative AI tools were used to polish the language of this manuscript.

\end{document}